\documentclass[letterpaper,journal]{IEEEtran}
\usepackage{amsmath,amsfonts,amssymb}
\usepackage{algorithmic}
\usepackage{algorithm}
\usepackage{array}
\usepackage[caption=false,font=normalsize,labelfont=sf,textfont=sf]{subfig}
\usepackage{textcomp}
\usepackage{stfloats}
\usepackage{url}
\usepackage{verbatim}
\usepackage{graphicx}
\usepackage{color}
\usepackage{cite}
\newtheorem{proposition}{Proposition}

\renewcommand{\IEEEproofname}{Proof}
\renewcommand{\IEEEQED}{\IEEEQEDopen}
\floatname{algorithm}{Algorithm}

\begin{document}

\title{Channel-Consistent Generative Video Transmission With Adaptive Receiver-Side Refinement}

\author{Xuyang Chen,~\IEEEmembership{Member,~IEEE,} Daquan Feng,~\IEEEmembership{Member,~IEEE,}  Qi He,~\IEEEmembership{Member,~IEEE,} \\Guangtao Zhai,~\IEEEmembership{Fellow,~IEEE,} and Xiang-Gen Xia,~\IEEEmembership{Fellow,~IEEE}
\thanks{Xuyang Chen and Daquan Feng are with the College of Electronics and Information Engineering, Shenzhen University, Shenzhen 518060, China (email: chenxuyang2021@email.szu.edu.cn, fdquan@szu.edu.cn).}
\thanks{Qi He is with the National Key Laboratory of Wireless Communications, University of Electronic Science and Technology of China, Chengdu 611731, China (e-mail: heqi@uestc.edu.cn).}
\thanks{Guangtao Zhai is with the Institute of Image Communication and Network Engineering, Shanghai Jiao Tong University, Shanghai 200240, China (e-mail: zhaiguangtao@sjtu.edu.cn).}
\thanks{Xiang-Gen Xia is with the Department of Electrical and Computer Engineering, University of Delaware, Newark, DE 19716, USA (e-mail: xxia@ee.udel.edu).}}

\markboth{IEEE Transactions on Wireless Communications}%
{Channel-Consistent Generative Video Transmission With Adaptive Receiver-Side Refinement}

\maketitle

\begin{abstract}
Bandwidth-constrained wireless video transmission often suffers from severe loss of fine spatiotemporal details under noisy and fading channels. While pretrained video generative models offer strong priors to restore visual realism, their outputs may drift from the transmitted video, and guiding them via backpropagation through the generative backbone is computationally expensive. To address this, we propose adaptive channel-consistent refinement (ACCoR) for variable-rate wireless video transmission. A lightweight joint source-channel coding (JSCC) transceiver operates in a frozen three-dimensional variational autoencoder latent space and supports multiple transmission rates in a single encoding pass. At the receiver, the coarse JSCC reconstruction initializes a shortened flow-matching trajectory using a frozen video prior. At each denoising step, ACCoR fixes the predicted clean latent and refines it against the received channel symbols by solving a locally linearized, channel-noise-aware quadratic subproblem via matrix-free conjugate gradient (CG), avoiding backpropagation through the generative backbone. An adaptive stopping rule based on a computable upper bound on the remaining objective reduction automatically terminates CG iterations once a target relative accuracy is achieved. Experiments over additive white Gaussian noise and block Rayleigh fading channels show that ACCoR substantially improves perceptual video quality over deterministic JSCC and unguided generative baselines while preserving source fidelity, and that adaptive stopping matches fixed 32-iteration CG with $43.1\%$ fewer inner-loop Jacobian-product evaluations.
\end{abstract}


% ====================================================================
\section{Introduction}
% ====================================================================
\begin{figure}[t]
\centering
\includegraphics[width=\linewidth]{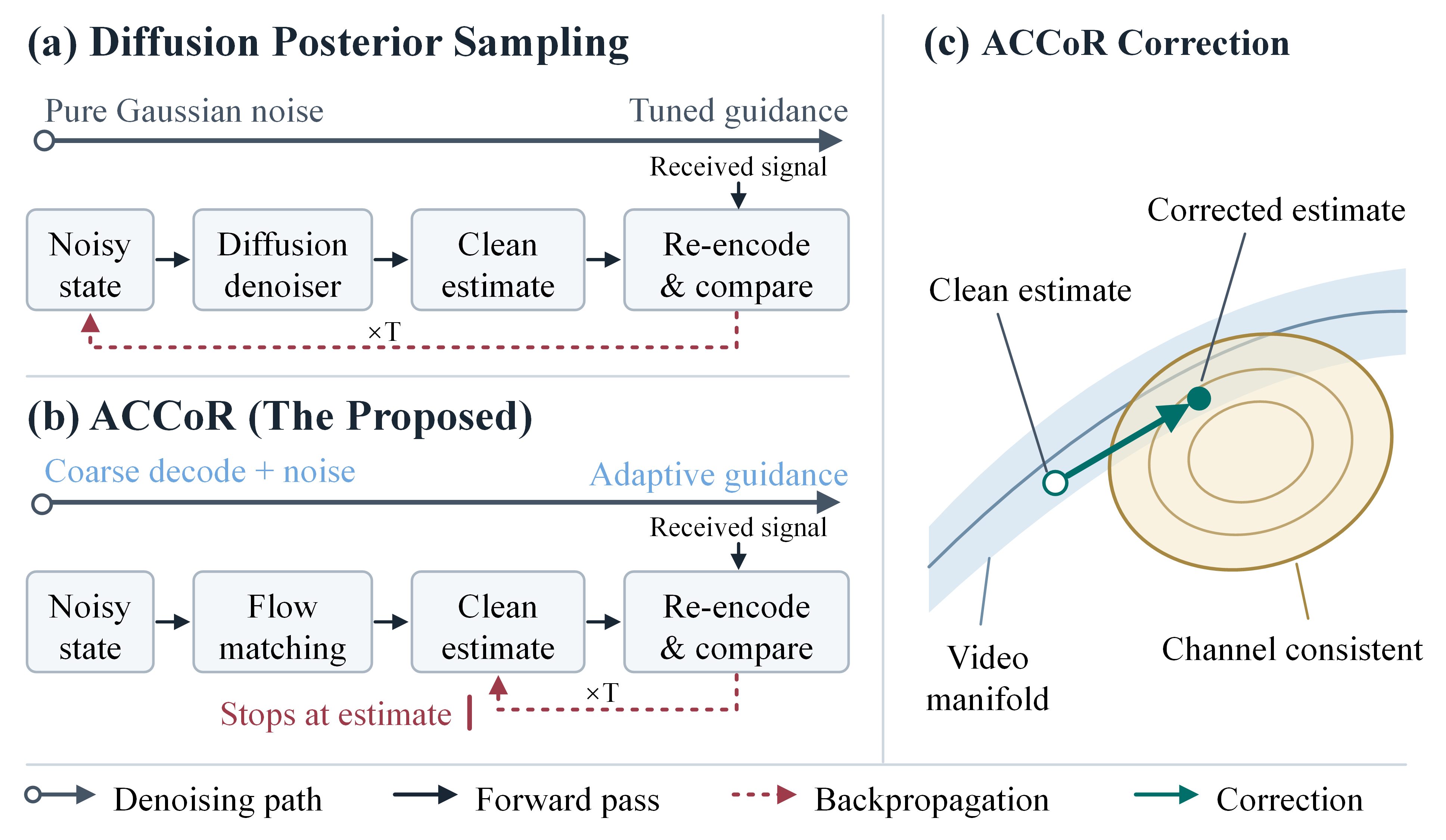}
\caption{Comparison of full-gradient observation guidance and the proposed decoupled predictor--corrector mechanism. ACCoR holds the predicted clean latent fixed and computes a local correction using the known encoder and channel observations, without backpropagation through the video generative model.}
\label{fig:paradigm_manifold}
\end{figure}
Video transmission over bandwidth-constrained, time-varying wireless links is central to immersive communications, remote interaction, and video monitoring. Conventional separate source--channel coding relies on inter-frame compression~\cite{sullivan2012hevc}, where decoding errors below the operating threshold trigger sharp quality drops and temporal error propagation. Inspired by semantic communications~\cite{gunduz2023semantic}, deep joint source-channel coding (DeepJSCC) maps visual signals directly to channel symbols~\cite{bourtsoulatze2019deepjscc}, and its adaptive image and video extensions achieve graceful degradation and flexible rate control~\cite{kurka2021bandwidth,tung2022deepwive,wang2023dvst}. However, under tight bandwidth or low reliability, distortion-driven deterministic decoders oversmooth uncertain textures. Perception--distortion theory~\cite{blau2018perception,blau2019rdp} motivates introducing generative priors to recover realistic spatiotemporal details.

Generative wireless receivers based on diffusion models and flow matching can synthesize sharp details from incomplete observations for both images and videos~\cite{wu2024cddm,fu2026ltt,li2026sdgsc,xie2025wvscd,fu2026videoltt}. Nonetheless, visual realism alone does not ensure faithfulness to the transmitted source when generation is not explicitly verified against the received physical symbols. Conversely, observation-guided methods, such as diffusion posterior sampling (DPS)~\cite{chung2023dps} and DiffCom~\cite{wang2025diffcom}, constrain pretrained priors using the received symbols, but backpropagating observation gradients through the denoiser is prohibitively costly for high-dimensional video latents and large pretrained models such as Wan~\cite{wan2025report}. Although decoupled inverse solvers~\cite{chung2024dds,song2024resample,kim2025flowdps} separate prior prediction from data-fidelity updates, adapting them to variable-rate wireless video must address nonlinear learned encoders, fading-channel noise reliability, and high-dimensional latent refinement.

Designing such a generative video receiver poses three key challenges: (i) how to use the received channel symbols to keep a frozen video generative model faithful to the source without backpropagating through the video backbone; (ii) how to balance the video prior against physical observations across varying noise, fading, and transmission rates, avoiding noise overfitting at low reliability while preserving real details at high reliability; and (iii) how to decide when to stop iterative refinement in high-dimensional video latent spaces without knowing the ground-truth video. To address these challenges, we propose adaptive channel-consistent refinement (ACCoR) for variable-rate wireless video transmission. Its key distinction from DPS-type methods is illustrated in Fig.~\ref{fig:paradigm_manifold}. A lightweight JSCC transceiver operates in the latent space of a frozen three-dimensional variational autoencoder (3D VAE), using prefix-nested symbol groups for single-pass multi-rate transmission. At the receiver, the coarse JSCC latent initializes a shortened flow-matching trajectory of a frozen video prior. At each denoising step, ACCoR holds the predicted clean latent fixed, locally linearizes the encoder and channel mapping with channel-noise-aware proximal regularization to form a symmetric positive definite linear system, solves it via matrix-free conjugate gradient (CG), and terminates once a computable upper bound on the remaining local objective reduction satisfies a prescribed relative threshold.
\begin{table*}[t]
\caption{Comparison of Reconstruction Mechanisms in Representative Wireless Visual Transmission Schemes}
\label{tab:scheme_comparison}
\centering
\footnotesize
\setlength{\tabcolsep}{5pt}
\renewcommand{\arraystretch}{1.16}
\begin{tabular}{@{}p{0.25\textwidth}p{0.075\textwidth}p{0.23\textwidth}p{0.35\textwidth}@{}}
\hline
\textbf{Scheme} & \textbf{Source} & \textbf{Reconstruction} & \textbf{Key mechanism} \\
\hline
DeepWiVe / DVST~\cite{tung2022deepwive,wang2023dvst} & Video & Learned decoding & Motion information or spatiotemporal context \\
InverseJSCC / GenerativeJSCC~\cite{erdemir2023generative} & Image & GAN-based reconstruction & Inverse problem optimization or learned generative decoding \\
CDDM / DiffJSCC~\cite{wu2024cddm,yang2025diffjscc} & Image & Diffusion-assisted decoding & Channel denoising or learned conditional guidance \\
LTT / OSD-JSCC-P~\cite{fu2026ltt,tang2026osdjsccp} & Image & Flow matching or one-step diffusion & Channel-dependent flow transport or progressive one-step reconstruction \\
DiffCom / HiFi-DiffCom~\cite{wang2025diffcom} & Image & Pretrained diffusion prior & Iterative physical observation guidance; adaptive initialization in HiFi-DiffCom \\
WVSC-D / Video LTT~\cite{xie2025wvscd,fu2026videoltt} & Video & Diffusion or flow matching & Multi-frame compensation or integration of late-arriving information \\
\textbf{ACCoR (Proposed)} & Video & Frozen video flow prior & Channel-aware local quadratic refinement, matrix-free CG, and a local objective-reduction guarantee \\
\hline
\end{tabular}
\end{table*}
The main contributions of this paper are summarized as follows:
\begin{itemize}
    \item We propose ACCoR, a generative wireless video receiver integrating single-pass variable-rate latent-space JSCC with a frozen pretrained video prior, decoupling prior prediction from explicit channel-consistency refinement to avoid backpropagation through the video backbone.
    \item We formulate a regularized local quadratic refinement problem that accounts for channel noise, block-flat fading, and the denoising step size, and derive an equivalent linear system revealing how the effective signal-to-noise ratio (SNR) governs the regularization weight and numerical conditioning. We further solve it via matrix-free CG using lightweight encoder Jacobian-vector products (JVPs) and vector-Jacobian products (VJPs), with a computable stopping criterion guaranteeing a prescribed fraction of the optimal local objective reduction without ground-truth access.
    \item We validate ACCoR over additive white Gaussian noise (AWGN) and block Rayleigh fading channels across multiple SNR and bandwidth regimes, demonstrating substantial perceptual improvements over JSCC-only and unguided generative baselines while cutting inner-loop Jacobian-product evaluations by $43.1\%$ relative to fixed 32-iteration CG with comparable reconstruction quality.
\end{itemize}

Section~\ref{sec:related_work} reviews related work, Section~\ref{sec:system_model} presents the system model and maximum a posteriori (MAP) formulation, Section~\ref{sec:proposed_method} details ACCoR and its complexity, Section~\ref{sec:experiments} reports experimental results, and Section~\ref{sec:conclusion} concludes the paper.

% \textit{Notation:} Boldface lowercase letters (e.g., $\mathbf z$ and $\mathbf y$) denote vectors, and boldface uppercase letters (e.g., $\mathbf V$, $\mathbf H_{\mathrm{ch}}$, and $\mathbf J$) denote matrices or higher-order tensors. The nonbold scalar $H$ denotes the video frame height. The notation $\|\cdot\|_2$ denotes the Euclidean norm of a vector, the spectral norm of a matrix, or the Euclidean norm of a flattened higher-order tensor; $(\cdot)^\top$ and $(\cdot)^*$ denote transposition and complex conjugation, respectively. Let $\mathbf I_m$ denote the $m\times m$ identity matrix. The real Gaussian and circularly symmetric complex Gaussian distributions are denoted by $\mathcal N(\boldsymbol\mu,\boldsymbol\Sigma)$ and $\mathcal{CN}(\boldsymbol\mu,\boldsymbol\Sigma)$, respectively. The flow initialization noise, relative CG stopping threshold, and normalized time-step width are denoted by $\boldsymbol\xi$, $\varepsilon$, and $\Delta s_i$, respectively.

% ====================================================================
\section{Related Work}
\label{sec:related_work}
% ====================================================================

\subsection{Deep Joint Source-Channel Coding for Wireless Visual Transmission}
End-to-end DeepJSCC~\cite{bourtsoulatze2019deepjscc} jointly learns visual representation and channel protection without separate compression and channel coding. To adapt a single model across operating conditions, subsequent works introduce progressive bandwidth agility, adaptive rate control, channel-aware attention, learned entropy allocation, and Transformer backbones~\cite{kurka2021bandwidth,yang2022adaptive,xu2022attention,dai2022ntscc,yang2025swinjscc}. For wireless video, DeepWiVe~\cite{tung2022deepwive}, deep video semantic transmission (DVST)~\cite{wang2023dvst}, and MDVSC~\cite{bao2025mdvsc} exploit motion compensation, spatiotemporal context, and shared latent representations to reduce temporal redundancy. While these designs improve robustness, distortion-oriented decoders still oversmooth fine textures under severe bandwidth or noise constraints. Building on this line, we construct a lightweight variable-rate transceiver directly in a pretrained 3D VAE latent space, exposing a differentiable observation interface for generative video refinement.

\subsection{Generative Wireless Visual Communication}
Motivated by perception--distortion tradeoffs~\cite{blau2018perception,blau2019rdp}, generative wireless receivers have progressed from GAN-based JSCC~\cite{erdemir2023generative} to diffusion-based channel denoising and conditional semantic decoding, including CDDM~\cite{wu2024cddm}, DiffJSCC~\cite{yang2025diffjscc}, and SGD-JSCC~\cite{zhang2026sgdjscc}. More recently, flow matching~\cite{lipman2023fm,liu2023rectified} and one-step diffusion have accelerated image reconstruction in LTT~\cite{fu2026ltt}, OSD-JSCC~\cite{tang2026osdjscc}, and progressive multi-rate OSD-JSCC-P~\cite{tang2026osdjsccp}. For wireless video, generative priors have been extended to keyframe semantic guidance~\cite{li2026sdgsc}, decoupled diffusion multi-frame compensation (WVSC-D)~\cite{xie2025wvscd}, and flow matching with late-arriving information (Video LTT)~\cite{fu2026videoltt}. Distinct from conditional generative decoders trained or adapted to specific channel interfaces, ACCoR directly enforces physical symbol consistency at intermediate clean predictions within a frozen video flow model.

\subsection{Observation-Consistent Reconstruction With Generative Priors}
Pretrained diffusion models have been widely applied to inverse problems via linear posterior restoration (DDRM~\cite{kawar2022ddrm}) and noisy nonlinear guidance (DPS~\cite{chung2023dps}), though per-step backpropagation through large denoisers is computationally heavy. To decouple prior prediction from data-fidelity updates, recent diffusion and flow-based solvers incorporate plug-and-play steps, CG updates, latent resampling, and annealed posterior sampling, including DiffPIR~\cite{zhu2023diffpir}, DDS~\cite{chung2024dds}, ReSample~\cite{song2024resample}, DAPS~\cite{zhang2025daps}, FlowDPS~\cite{kim2025flowdps}, PnP-Flow~\cite{martin2025pnpflow}, and Flower~\cite{pourya2026flower}. In wireless communications, DiffCom and HiFi-DiffCom~\cite{wang2025diffcom} combine received-symbol guidance with source-dependent initialization~\cite{meng2022sdedit}. Table~\ref{tab:scheme_comparison} compares representative wireless reconstruction mechanisms. Grounded in standard CG and convex optimization~\cite{hestenes1952cg,nocedal2006optimization,boyd2004convex}, ACCoR adapts decoupled matrix-free refinement to nonlinear variable-rate video JSCC with channel-aware regularization and a computable local objective-reduction stopping bound.

\section{System Model and Problem Formulation}
\label{sec:system_model}

\begin{figure*}[t]
\centering
\includegraphics[width=0.96\textwidth]{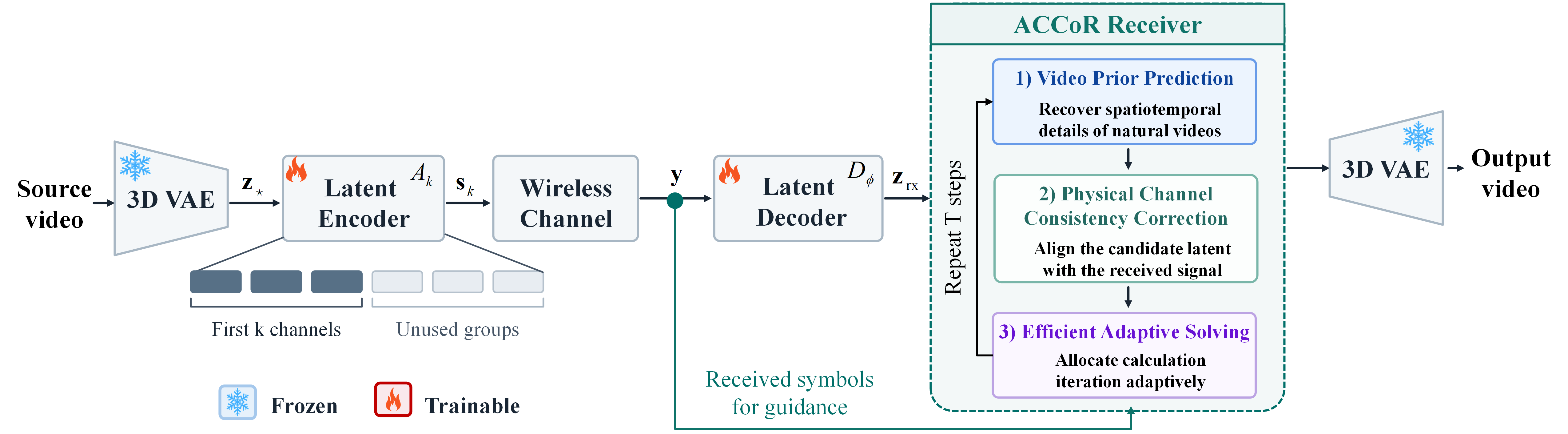}
\caption{Overall architecture of the proposed ACCoR wireless video transmission system. At the transmitter, $A_k$ selects the first $k$ channel groups for variable-rate transmission. At the receiver, the received symbols $\mathbf{y}$ are used both to obtain the coarse reconstruction $\mathbf{z}_{\mathrm{rx}}$ via $D_{\boldsymbol{\phi}}$ and to guide the iterative $T$-step ACCoR receiver through video prior prediction, physical channel consistency correction, and efficient adaptive solving.}
\label{fig:system_architecture}
\end{figure*}

We consider video transmission over a bandwidth-constrained wireless channel, as illustrated in Fig.~\ref{fig:system_architecture}. The transmitter performs variable-rate JSCC in the latent space of a pretrained video generative model. The receiver first obtains a coarse reconstruction and subsequently recovers video details by combining the generative prior with the received symbols. This section establishes the encoding, channel, and coarse reconstruction models and provides a Bayesian motivation for generative reception with channel-consistency refinement.

\subsection{Variable-Rate Latent-Space JSCC Encoding}
\label{subsec:prefix_jscc_tx}

Consider an RGB video window $\mathbf V\in[0,1]^{3\times F\times H\times W}$ comprising $F$ frames of spatial resolution $H\times W$. To align the wireless transmission representation with the latent space of the pretrained generative model at the receiver, the transmitter extracts a spatiotemporal latent representation using a frozen pretrained three-dimensional causal variational autoencoder (3D VAE) $\mathcal E_{\mathrm{vae}}$ and performs channel-wise standardization using the pretrained statistics $\boldsymbol\mu_{\mathrm{vae}},\boldsymbol\sigma_{\mathrm{vae}}\in\mathbb R^{C_z}$:
\begin{equation}
\label{eq:vae_standardize}
\mathbf{z}_\star = \frac{\mathcal{E}_{\mathrm{vae}}(2\mathbf{V} - 1) - \boldsymbol{\mu}_{\mathrm{vae}}}{\boldsymbol{\sigma}_{\mathrm{vae}}} \in \mathbb{R}^{C_z \times F' \times H' \times W'},
\end{equation}
where $\mathbf z_\star$ denotes the source video latent with real-valued dimension $N_z=C_zF'H'W'$. This standardization ensures that the overall numerical scale of the latent is compatible with the pretrained flow-matching model. The corresponding pixel-domain decoding mapping combines inverse standardization, the original VAE decoder, and pixel clipping as
\begin{equation}
\label{eq:vae_decode_wrapper}
\mathcal{D}_{\mathrm{vae}}(\mathbf{z}) \triangleq \operatorname{clip}_{[0,1]}\!\left( \frac{\mathcal{D}_{\mathrm{vae}}^{\mathrm{raw}}\!\left(\mathbf{z} \odot \boldsymbol{\sigma}_{\mathrm{vae}} + \boldsymbol{\mu}_{\mathrm{vae}}\right) + 1}{2} \right),
\end{equation}
where $\mathbf{z}\in\mathbb{R}^{C_z\times F'\times H'\times W'}$ denotes an arbitrary standardized latent tensor, $\mathcal{D}_{\mathrm{vae}}^{\mathrm{raw}}(\cdot)$ is the frozen pretrained 3D VAE decoder, $\odot$ denotes element-wise multiplication with channel-wise broadcasting, and $\operatorname{clip}_{[0,1]}(\cdot)$ clips pixel values element-wise to $[0,1]$.

In this latent space, a lightweight three-dimensional convolutional network $f_{\boldsymbol\varphi}:\mathbb R^{C_z\times F'\times H'\times W'}\to\mathbb R^{2K_{\max}\times F'\times H'\times W'}$ jointly performs feature compression and mapping to channel symbols, where $\boldsymbol\varphi$ denotes the trainable parameters. The encoder uses $3\times3\times3$ kernels that convolve jointly over the latent time, height, and width axes. The network output is reshaped into a tensor of real-valued in-phase/quadrature (I/Q) pairs $\mathbf U\in\mathbb R^{K_{\max}\times2\times F'\times H'\times W'}$. To support multiple rate configurations $\mathcal K\subseteq\{1,\ldots,K_{\max}\}$ with a single encoding pass, the complex-symbol channels are partitioned into $G$ disjoint incremental groups $\mathcal G_1,\ldots,\mathcal G_G$, such that each rate configuration $k\in\mathcal K$ corresponds to the first $L(k)$ groups, with $\sum_{g=1}^{L(k)}|\mathcal G_g|=k$.

Directly truncating a globally normalized codeword may result in different average symbol powers across rate configurations. To avoid this issue, the average energy per complex symbol is computed independently for each group as $P_g(\mathbf U)=\|\mathbf U_{\mathcal G_g}\|_2^2/(|\mathcal G_g|F'H'W')$, followed by normalization as $\tilde{\mathbf U}_{\mathcal G_g}=\mathbf U_{\mathcal G_g}/\sqrt{\max(P_g(\mathbf U),\varepsilon_0)}$, where $\varepsilon_0>0$ is a lower bound for numerical stability. Given the selected rate configuration $k$, the first $k$ normalized complex-symbol channels are flattened with interleaved I/Q components, yielding $M_k=kF'H'W'$ complex channel symbols. The composite encoding, normalization, and truncation mapping are denoted by $A_k$:
\begin{equation}
\label{eq:tx_operator}
\mathbf{s}_k = A_k(\mathbf{z}_\star) \in \mathbb{R}^{2M_k}.
\end{equation}
The channel bandwidth ratio (CBR) is defined as the number of complex channel uses per RGB scalar sample:
\begin{equation}
\label{eq:cbr_def}
\rho_k = \frac{M_k}{3 F H W}.
\end{equation}
Because the groups are normalized independently, the average transmit energy per complex symbol at any rate configuration satisfies
\begin{equation}
\label{eq:unit_tx_power}
\frac{1}{M_k}\|\mathbf{s}_k\|_2^2 = \sum_{g=1}^{L(k)} \frac{|\mathcal{G}_g|}{k} \frac{P_g(\mathbf{U})}{\max\!\left(P_g(\mathbf{U}), \varepsilon_0\right)} \le 1.
\end{equation}
In ~\eqref{eq:unit_tx_power}, the energy ratio of each group is at most $1$, and the group weights sum to $1$. Equality holds when $P_g(\mathbf U)\ge\varepsilon_0$ for all transmitted groups. Thus, all rate configurations share a common unit average transmit-power upper bound and a nested codeword structure, without requiring re-encoding for each configuration.

\subsection{Wireless Channel Model}
\label{subsec:wireless_channel}

The real-valued I/Q observation vector at the receiver is given by
\begin{equation}
\label{eq:unified_channel_real}
\mathbf{y} = \mathbf H_{\mathrm{ch}} A_k(\mathbf{z}_\star) + \mathbf{n}, \quad \mathbf{n} \sim \mathcal{N}\!\left(\mathbf{0}, \sigma_{\mathrm{ch}}^2 \mathbf{I}_{2M_k}\right),
\end{equation}
where $\sigma_{\mathrm{ch}}^2=N_0/2$ is the noise variance per real-valued component, and $N_0>0$ is the noise power per complex symbol. Let $h$ denote the complex channel gain shared by all symbols in a codeword. For AWGN, the channel leaves the I/Q components unchanged before adding noise, so $h=1$ and $\mathbf H_{\mathrm{ch}}=\mathbf I_{2M_k}$. For flat Rayleigh fading, $h\sim\mathcal{CN}(0,1)$. The complex channel matrix is $h\mathbf I_{M_k}$. With interleaved I/Q components, the real-equivalent matrix $\mathbf H_{\mathrm{ch}}\in\mathbb R^{2M_k\times2M_k}$ is block diagonal, with one copy of the following $2\times2$ block per symbol:
\begin{equation}
\begin{bmatrix}
\Re h & -\Im h\\
\Im h & \Re h
\end{bmatrix}.
\end{equation}
Hence, $\mathbf H_{\mathrm{ch}}^\top\mathbf H_{\mathrm{ch}}=|h|^2\mathbf I_{2M_k}$ and, for $h\ne0$, $\mathbf H_{\mathrm{ch}}^{-1}=|h|^{-2}\mathbf H_{\mathrm{ch}}^\top$. We assume that channel state information (CSI) is unavailable at the transmitter but perfectly known at the receiver, which also knows $k$ and $N_0$.

Based on the unit transmit power, the average SNR and the effective SNR for the current fading realization are defined as
\begin{equation}
\label{eq:snr_def}
\begin{aligned}
\gamma &=10\log_{10}(1/N_0),\\
\gamma_{\mathrm{eff}}&=10\log_{10}(|h|^2/N_0).
\end{aligned}
\end{equation}
Both quantities are expressed in dB and coincide for the AWGN channel. The effective SNR characterizes the reliability of the current observations and is used for subsequent coarse reconstruction, denoising scheduling, and channel-consistency refinement.

\subsection{Latent-Space JSCC Decoding and Training}
\label{subsec:channel_coarse_rx}

To obtain an initial latent representation associated with the source video, the receiver first performs zero-forcing equalization:
\begin{equation}
\label{eq:equalized_channel}
\begin{aligned}
\mathbf y_{\mathrm{eq}}&=\mathbf H_{\mathrm{ch}}^{-1}\mathbf y
=A_k(\mathbf z_\star)+\tilde{\mathbf n},\\
\tilde{\mathbf n}\mid h&\sim\mathcal N\!\left(\mathbf0,\frac{N_0}{2|h|^2}\mathbf I_{2M_k}\right).
\end{aligned}
\end{equation}
After zero-padding the last $K_{\max}-k$ untransmitted complex-symbol channels, the decoder $D_{\boldsymbol\phi}$ reconstructs a coarse latent conditioned on the rate configuration and effective SNR:
\begin{equation}
\label{eq:coarse_decode}
\mathbf{z}_{\mathrm{rx}} = D_{\boldsymbol{\phi}}\!\left(\mathbf{y}_{\mathrm{eq}}, k, \gamma_{\mathrm{eff}}\right) \in \mathbb{R}^{C_z \times F' \times H' \times W'},
\end{equation}
where $\boldsymbol\phi$ denotes the trainable parameters. Direct VAE decoding yields the baseline JSCC reconstruction $\hat{\mathbf V}_{\mathrm{jscc}}=\mathcal D_{\mathrm{vae}}(\mathbf z_{\mathrm{rx}})$. To accommodate multiple CBR and SNR configurations with a single network, the decoder sums the rate embedding $\mathbf e_{\mathrm{rate}}(k)$ and SNR embedding $\mathbf e_{\mathrm{snr}}(\gamma_{\mathrm{eff}})$ and applies feature-wise linear modulation (FiLM) via learned per-block affine scaling and bias vectors to the channel features of the three-dimensional residual blocks.

During training, $\boldsymbol\varphi$ and $\boldsymbol\phi$ are jointly optimized exclusively over AWGN channels by minimizing the frame-wise learned perceptual image patch similarity (LPIPS) loss and the latent-space mean squared error (MSE) across multiple rate and SNR configurations:
\begin{equation}
\label{eq:jscc_train_loss}
\begin{aligned}
\mathcal{L}_{\mathrm{JSCC}}(\boldsymbol{\varphi}, \boldsymbol{\phi}) = \mathbb{E}_{\mathbf{V}, k, \gamma, \mathbf{n}} \Bigg[
&\frac{1}{F}\sum_{f=1}^{F} d_{\mathrm{LPIPS}}\!\left(\mathbf{V}_f, \hat{\mathbf{V}}_{\mathrm{jscc},f}\right) \\
&+ \frac{\lambda_{\mathrm{lat}}}{N_z}\|\mathbf{z}_{\mathrm{rx}} - \mathbf{z}_\star\|_2^2 \Bigg],
\end{aligned}
\end{equation}
where $\mathbf V_f$ and $\hat{\mathbf V}_{\mathrm{jscc},f}$ denote the $f$-th frame of the source and JSCC-reconstructed videos, respectively, and $\lambda_{\mathrm{lat}}>0$ is the latent supervision weight. Both the VAE and the pretrained video generative model remain frozen, and the JSCC encoder and decoder parameters are fixed after training. As shown in~\eqref{eq:equalized_channel}, conditioned on a given nonzero $h$, the equalized channel is equivalent to an AWGN channel at the corresponding effective SNR. Thus, the conditional decoder trained over AWGN channels can be directly applied to the considered block-flat fading scenario, although its actual performance still depends on the training SNR range and generalization capability. The receiver retains a local copy of the frozen encoder $A_k$, the original observation $\mathbf y$, and the channel parameters for subsequent refinement at inference time, without retraining the generative model for fading channels.

\subsection{MAP Problem Formulation}
\label{subsec:problem_formulation}

Under limited bandwidth or low SNR, multiple source video latents may be compatible with the same noisy observation. Even when trained with a perceptual loss, a deterministic JSCC decoder may struggle to recover fine-grained textures and motion boundaries. Generative models can supply plausible spatiotemporal details, but relying solely on the generative prior may lead to deviations from the transmitted content. Therefore, we constrain reconstruction using both the natural video prior and physical channel observations.

Let $p_{\mathrm{data}}(\mathbf z)$ denote the natural video latent prior. According to~\eqref{eq:unified_channel_real}, the likelihood of the channel observation given a candidate $\mathbf z$ is
\begin{equation}
\label{eq:channel_likelihood}
p(\mathbf{y} \mid \mathbf{z}, k, h, N_0) = \frac{1}{\left(\pi N_0\right)^{M_k}} \exp\!\left( -\frac{\|\mathbf{y} - \mathbf H_{\mathrm{ch}} A_k(\mathbf{z})\|_2^2}{N_0} \right).
\end{equation}
Assuming that the video prior is independent of the specified channel parameters and rate configuration, Bayes' rule gives a posterior density proportional to $p(\mathbf y\mid\mathbf z,k,h,N_0)p_{\mathrm{data}}(\mathbf z)$. Taking the negative logarithm and omitting the constants independent of $\mathbf z$ yields the MAP reconstruction objective:
\begin{equation}
\label{eq:global_map_problem}
\mathbf{z}_{\mathrm{MAP}} \in \arg\min_{\mathbf{z}} \left\{ \frac{\|\mathbf{y} - \mathbf H_{\mathrm{ch}} A_k(\mathbf{z})\|_2^2}{N_0} - \log p_{\mathrm{data}}(\mathbf{z}) \right\}.
\end{equation}
The first term encourages agreement between the actual received symbols and those predicted by applying the local encoder and channel mapping to the candidate, with $1/N_0$ accounting for the noise level. The second term favors plausible latent representations under the natural video distribution. Fitting the observations alone may lead to noise overfitting, whereas relying solely on the prior may yield content inconsistent with the source video.

Directly optimizing ~\eqref{eq:global_map_problem} poses three challenges. First, the pretrained generative model characterizes the video prior implicitly, making its density and gradient difficult to evaluate directly. Moreover, a full generative trajectory initialized from pure noise is costly and lacks source-specific initialization. Second, full-gradient guidance as in DPS~\cite{chung2023dps,wang2025diffcom} requires observation gradients to propagate through a large three-dimensional diffusion Transformer (DiT), incurring substantial computational and GPU memory overhead. Finally, even if refinement is reduced to a local quadratic optimization problem, explicit construction of high-dimensional matrices remains impractical. A fixed iteration count does not account for differences in CG convergence across denoising steps. Motivated by these challenges, Section~\ref{sec:proposed_method} develops a MAP-inspired predictor--corrector receiver rather than directly solving the original nonconvex MAP objective.

\section{Proposed ACCoR Receiver}
\label{sec:proposed_method}

\begin{figure*}[t]
\centering
\includegraphics[width=0.96\textwidth]{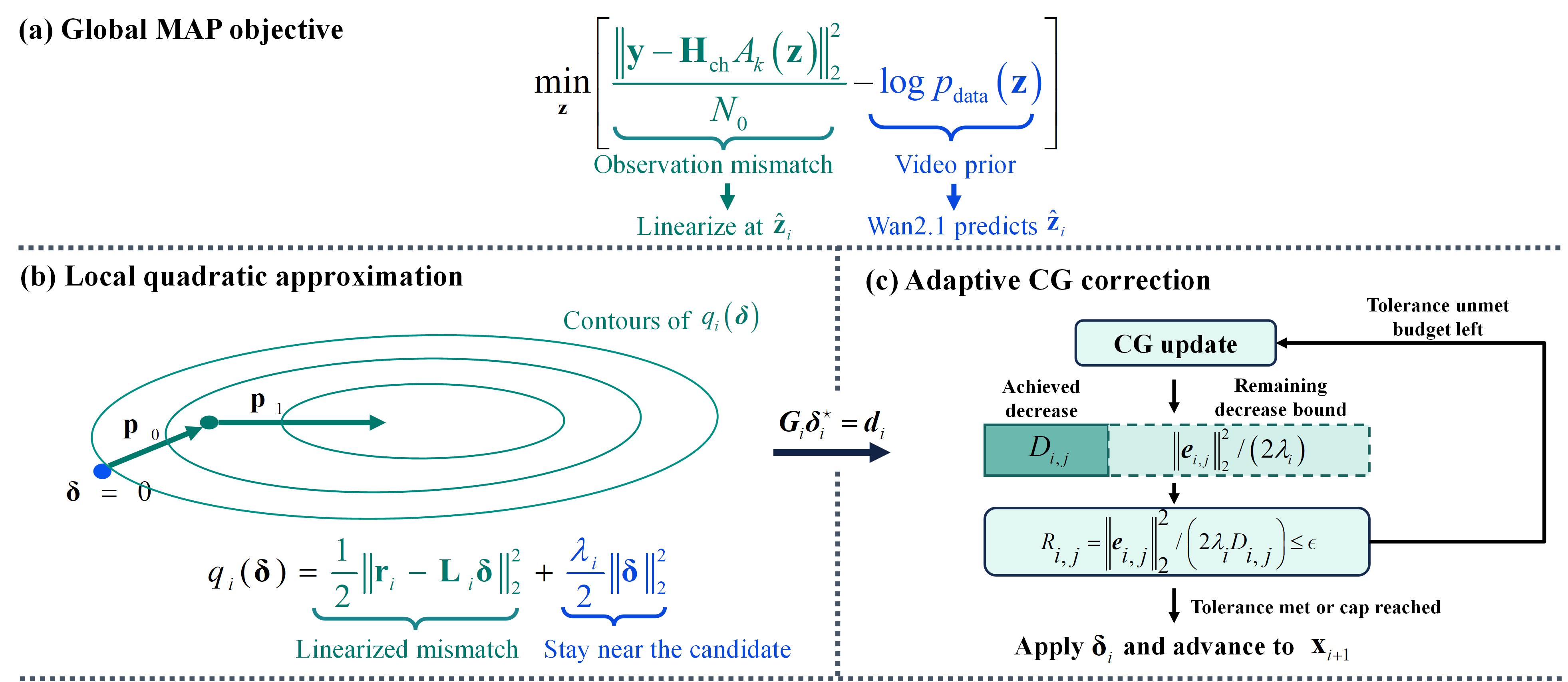}

\caption{Refinement within a single flow-matching denoising step of ACCoR: (a) prediction by the frozen video prior and observation linearization; (b) regularized local quadratic modeling and CG solution; (c) adaptive stopping based on an upper bound on the remaining objective reduction and subsequent state update.}

\label{fig:local_opt_principle}
\end{figure*}

We propose ACCoR to decouple prediction by a pretrained video prior from refinement using physical observations. The coarse JSCC reconstruction first initializes a shortened flow-matching denoising trajectory. At each denoising step, the frozen video generative model predicts a clean latent candidate, which is subsequently refined using the original received symbols and the local encoder. To avoid backpropagation through the large generative model and explicit high-dimensional matrix computations, ACCoR formulates refinement as a regularized local quadratic problem and solves it using matrix-free CG with an adaptive stopping criterion. Fig.~\ref{fig:local_opt_principle} illustrates the refinement mechanism within a single step. Table~\ref{tab:accor_notation} summarizes the principal notation used in the following sections.

\begin{table}[t]
\caption{Principal Notation of ACCoR}
\label{tab:accor_notation}
\centering
\footnotesize
\setlength{\tabcolsep}{3pt}
\renewcommand{\arraystretch}{1.13}
\begin{tabular}{@{}lp{0.62\columnwidth}@{}}
\hline
Symbol & Description \\
\hline
$\mathbf z_\star,\mathbf z_{\mathrm{rx}}$ & Source and coarse reconstructed latents \\
$\mathbf x_i,\hat{\mathbf z}_i$ & Noisy flow state and clean candidate \\
$\boldsymbol\delta_i,\boldsymbol\delta_i^\star$ & Applied and locally optimal corrections \\
$\boldsymbol\delta_{i,j}$ & Correction after $j$ inner iterations \\
$\mathbf r_i,\mathbf e_{i,j}$ & Observation and normal-equation residuals \\
$\mathbf J_i,\mathbf L_i$ & Encoder and composite-mapping Jacobians \\
$\mathbf G_i,\mathbf d_i$ & Local Hessian and right-hand-side vector \\
$\sigma_{\mathrm{ch}},\sigma_i$ & Channel noise standard deviation and flow noise scale \\
$\tau_i,\lambda_i$ & Proximal scale and damping coefficient \\
$B,\varepsilon$ & Shared regularization parameter and stopping threshold \\
$T,m_i$ & Number of denoising steps and CG iterations performed \\
$D_{i,j},D_i^\star$ & Achieved and optimal objective reductions \\
\hline
\end{tabular}
\end{table}

\subsection{JSCC-Guided Prediction With a Video Prior}
\label{subsec:partial_flow_landing}

We employ the frozen Wan2.1 text-to-video model~\cite{wan2025report}, based on rectified flow~\cite{liu2023rectified}, as the spatiotemporal prior. Flow matching~\cite{lipman2023fm} learns a velocity field that progressively maps noisy latent states to clean video representations. Along its straight-line training path, the source latent and independent standard Gaussian noise $\boldsymbol\xi\sim\mathcal N(\mathbf0,\mathbf I_{N_z})$ are interpolated according to the noise scale $\sigma\in[0,1]$:
\begin{equation}
\label{eq:rf_linear_path}
\mathbf{x}_{\sigma} = (1 - \sigma)\mathbf{z}_\star + \sigma \boldsymbol{\xi}, \quad \frac{\partial \mathbf{x}_{\sigma}}{\partial \sigma} = \boldsymbol{\xi} - \mathbf{z}_\star,
\end{equation}
where $\sigma=0$ corresponds to the clean latent and $\sigma=1$ corresponds to pure noise. The linear relationship along this path allows the predicted velocity to be used to estimate the clean latent and noise components associated with the current state.

\subsubsection{Coarse-Reconstruction-Guided Initialization}

Since the source latent is unknown, we exploit the coarse reconstruction $\mathbf z_{\mathrm{rx}}$ to provide source-specific information rather than initiating generation from pure noise. Perturbing the coarse reconstruction at an intermediate noise scale makes the initial state compatible with the input form of the pretrained flow model while retaining some generative flexibility for detail restoration. For each video window, we independently sample $\boldsymbol\xi_0\sim\mathcal N(\mathbf0,\mathbf I_{N_z})$, initialize at $\sigma_0\in(0,1)$, and adopt a uniformly decreasing grid with $T$ steps:
\begin{equation}
\label{eq:partial_landing_init}
\mathbf{x}_0 = (1 - \sigma_0)\mathbf{z}_{\mathrm{rx}} + \sigma_0 \boldsymbol{\xi}_0, \quad \sigma_i = \sigma_0\!\left(1 - \frac{i}{T}\right),
\end{equation}
where $i=0,\ldots,T$. A smaller $\sigma_0$ provides less perturbations to the coarse reconstruction, whereas a larger $\sigma_0$ provides greater generative flexibility at the expense of potentially larger deviations from the source content. The number of denoising steps, $T=T(\gamma_{\mathrm{eff}})$, is determined by a predefined lookup rule based on the effective SNR to control generative inference overhead.

\subsubsection{Gradient-Free Prediction and Corrected State Update}

At the $i$-th denoising step, the receiver queries the frozen velocity field $\mathbf v_{\boldsymbol\theta}$ once, given the current state $\mathbf x_i$, the scaled timestep $\sigma_iN_{\mathrm{train}}$, and a precomputed empty-text prompt embedding $\mathbf c_{\varnothing}$, where $N_{\mathrm{train}}$ is the pretrained time-scale factor. From the linear relationship in~\eqref{eq:rf_linear_path}, the clean candidate and noise estimate are obtained as
\begin{subequations}
\label{eq:rf_decomposition}
\begin{align}
\mathbf{v}_i &= \mathbf{v}_{\boldsymbol{\theta}}\!\left(\mathbf{x}_i, \sigma_i N_{\mathrm{train}}, \mathbf{c}_{\varnothing}\right), \label{eq:v_query} \\
\hat{\mathbf{z}}_i &= \mathbf{x}_i - \sigma_i \mathbf{v}_i, \label{eq:z_hat_decomp} \\
\hat{\boldsymbol{\xi}}_i &= \mathbf{x}_i + (1 - \sigma_i)\mathbf{v}_i. \label{eq:eps_hat_decomp}
\end{align}
\end{subequations}

Unlike full-gradient observation guidance that differentiates with respect to the noisy state $\mathbf x_i$, ACCoR holds $\hat{\mathbf z}_i$ fixed and directly optimizes a correction $\boldsymbol\delta_i$ in the clean latent space. Because the prediction needs not be differentiated with respect to $\mathbf x_i$, the velocity-field query can be performed with gradient computation disabled, and the subsequent refinement does not traverse the DiT backpropagation graph. Both the candidate and its linearization point remain fixed during refinement, without additional video model evaluations. After the refinement described in Sections~\ref{subsec:local_normal_eq} and \ref{subsec:adaptive_cg_solver}, the corrected candidate and noise estimate are recombined at the next noise scale:
\begin{equation}
\label{eq:predictor_corrector_ode}
\begin{aligned}
\mathbf{x}_{i+1}
&= (1 - \sigma_{i+1})\left(\hat{\mathbf{z}}_i + \boldsymbol{\delta}_i\right) + \sigma_{i+1}\hat{\boldsymbol{\xi}}_i \\
&= \mathbf{x}_i - (\sigma_i - \sigma_{i+1})\mathbf{v}_i + (1 - \sigma_{i+1})\boldsymbol{\delta}_i.
\end{aligned}
\end{equation}
The second line of~\eqref{eq:predictor_corrector_ode} shows that ACCoR adds the channel correction $(1-\sigma_{i+1})\boldsymbol\delta_i$ to the standard Euler flow-matching update. When the correction is zero, the update reduces to standard Euler denoising. Since $\sigma_T=0$, the terminal state is $\mathbf x_T=\hat{\mathbf z}_{T-1}+\boldsymbol\delta_{T-1}$, and the final reconstructed video is $\hat{\mathbf V}=\mathcal D_{\mathrm{vae}}(\mathbf x_T)$.

\subsection{Channel-Aware Latent-Space Consistency Refinement}
\label{subsec:local_normal_eq}

\subsubsection{Local Consistency Modeling}

Although the generated candidate incorporates information from the video prior, it may not be consistent with the actual received symbols. Using the local encoder and known channel, the receiver predicts the observation $\mathbf H_{\mathrm{ch}} A_k(\hat{\mathbf z}_i)$ associated with the candidate and exploits its discrepancy from the actual observation $\mathbf y$ to guide refinement. To facilitate matrix operations, the latent tensors are henceforth flattened into $N_z$-dimensional column vectors. Let the latent to be refined be $\mathbf z=\hat{\mathbf z}_i+\boldsymbol\delta$, where $\boldsymbol\delta\in\mathbb R^{N_z}$ is the correction to be optimized.

Because the encoder is nonlinear, directly optimizing the observation error still requires repeated nonlinear operations. To obtain a computationally tractable local problem, we define its Jacobian at the candidate $\hat{\mathbf z}_i$, assuming differentiability at this point, as $\mathbf J_i\triangleq\left.\partial A_k(\mathbf z)/\partial\mathbf z\right|_{\mathbf z=\hat{\mathbf z}_i}\in\mathbb R^{2M_k\times N_z}$. The differentiation encompasses the encoding network, group-wise normalization, and channel truncation. The Jacobian characterizes the local effects of small latent-space perturbations on the transmitted symbols. For sufficiently small corrections, we adopt the first-order Taylor approximation:
\begin{equation}
\label{eq:ak_taylor}
A_k(\hat{\mathbf{z}}_i + \boldsymbol{\delta}) \approx A_k(\hat{\mathbf{z}}_i) + \mathbf{J}_i \boldsymbol{\delta}.
\end{equation}
We further define the symbol observation residual at the current candidate and the Jacobian of the composite encoder--channel mapping as
\begin{equation}
\label{eq:symbol_residual}
\mathbf{r}_i \triangleq \mathbf{y} - \mathbf H_{\mathrm{ch}}A_k(\hat{\mathbf{z}}_i) \in \mathbb{R}^{2M_k}, \quad \mathbf{L}_i \triangleq \mathbf H_{\mathrm{ch}}\mathbf{J}_i \in \mathbb{R}^{2M_k \times N_z}.
\end{equation}
The nonlinear observation residual of the corrected candidate can then be approximated as
\begin{equation}
\label{eq:first_order_taylor}
\mathbf{y} - \mathbf H_{\mathrm{ch}}A_k(\hat{\mathbf{z}}_i + \boldsymbol{\delta}) \approx \mathbf{y} - \mathbf H_{\mathrm{ch}}\!\left(A_k(\hat{\mathbf{z}}_i) + \mathbf{J}_i \boldsymbol{\delta}\right) = \mathbf{r}_i - \mathbf{L}_i \boldsymbol{\delta}.
\end{equation}

Minimizing this residual alone may disrupt plausible structures in the generated candidate, particularly when the observations are unreliable. Since the frozen velocity field does not explicitly provide the log-density gradient or curvature of the true video prior, we do not perform a strict second-order expansion of $-\log p_{\mathrm{data}}$. Instead, we introduce an isotropic Gaussian surrogate $\tilde p_i(\mathbf z)=\mathcal N(\mathbf z;\hat{\mathbf z}_i,\tau_i^2\mathbf I_{N_z})$ centered at the clean candidate for local proximal regularization. Combining this surrogate with the linearized observation likelihood yields the MAP-inspired local quadratic cost
\begin{equation}
\label{eq:local_quadratic_cost}
Q_i(\boldsymbol{\delta}) \triangleq \frac{\left\|\mathbf{r}_i - \mathbf{L}_i \boldsymbol{\delta}\right\|_2^2}{2\sigma_{\mathrm{ch}}^2} + \frac{\left\|\boldsymbol{\delta}\right\|_2^2}{2\tau_i^2},
\end{equation}
where $\tau_i>0$ controls the strength of the penalty on deviations from the candidate. The first term in the right hand side of~\eqref{eq:local_quadratic_cost} exploits physical observations to reduce symbol mismatch, whereas the second term limits the magnitude of the deviation from the video-prior candidate. Optimizing this objective constitutes a local surrogate approach to the original MAP problem rather than an exact equivalent solution.

\subsubsection{Step-Size-Aware Regularization}

As the number of denoising steps increases, channel refinement is performed more frequently. If a fixed $\tau_i$ is used at every step, the cumulative correction penalty may not be consistently scaled across different temporal discretizations. To this end, we define the normalized step width $\Delta s_i\triangleq(\sigma_i-\sigma_{i+1})/\sigma_0$, satisfying $\sum_{i=0}^{T-1}\Delta s_i=1$. Interpreting $\boldsymbol\delta_i/\Delta s_i$ as the candidate correction velocity in normalized time, we introduce a shared regularization parameter $B>0$ and construct the discrete form of the quadratic velocity energy as
\begin{equation}
\label{eq:continuous_budget_integral}
\sum_{i=0}^{T-1} \frac{\Delta s_i}{2B}\left\|\frac{\boldsymbol{\delta}_i}{\Delta s_i}\right\|_2^2 = \sum_{i=0}^{T-1} \frac{\|\boldsymbol{\delta}_i\|_2^2}{2 B \Delta s_i}.
\end{equation}
Matching its per-step term to the proximal penalty in~\eqref{eq:local_quadratic_cost} yields
\begin{equation}
\label{eq:tau_budget_scaling}
\tau_i^2 = B \Delta s_i,
\end{equation}
For a uniform grid, $\Delta s_i=1/T$ and hence $\tau_i^2=B/T$. Therefore, increasing the number of denoising steps imposes a stronger per-step deviation penalty, without requiring a separate regularization scale for each value of $T$.

Multiplying $Q_i$ by the positive constant $\sigma_{\mathrm{ch}}^2$ does not change its minimizer. Defining the damping coefficient $\lambda_i=\sigma_{\mathrm{ch}}^2/\tau_i^2=N_0/(2\tau_i^2)>0$ yields the equivalent regularized least-squares objective
\begin{equation}
\label{eq:scaled_q_expand}
\begin{aligned}
q_i(\boldsymbol\delta)\triangleq\sigma_{\mathrm{ch}}^2 Q_i(\boldsymbol\delta)
=\tfrac12\|\mathbf r_i-\mathbf L_i\boldsymbol\delta\|_2^2
+\tfrac{\lambda_i}{2}\|\boldsymbol\delta\|_2^2.
\end{aligned}
\end{equation}
Differentiating $q_i$ gives $\nabla q_i(\boldsymbol\delta)=\mathbf G_i\boldsymbol\delta-\mathbf d_i$, where
\begin{equation}
\label{eq:vjp_direction}
\begin{aligned}
\mathbf d_i&\triangleq\mathbf L_i^\top\mathbf r_i
=\mathbf J_i^\top\mathbf H_{\mathrm{ch}}^\top\mathbf r_i,\\
\mathbf G_i&\triangleq\mathbf L_i^\top\mathbf L_i+\lambda_i\mathbf I_{N_z}.
\end{aligned}
\end{equation}
Here, $\mathbf d_i$ is the negative gradient of half the unscaled squared symbol error at the current candidate and specifies the initial correction direction. The matrix $\mathbf G_i$ is the Hessian of the local quadratic objective, characterizing observation sensitivity and regularization. Since $\mathbf L_i^\top\mathbf L_i$ is positive semidefinite and $\lambda_i>0$, we have $\mathbf G_i\succeq\lambda_i\mathbf I_{N_z}\succ\mathbf0$. Consequently, the local subproblem admits a unique minimizer $\boldsymbol\delta_i^\star$ that satisfies the normal equations:
\begin{equation}
\label{eq:normal_equation}
\mathbf{G}_i \boldsymbol{\delta}_i^\star = \mathbf{d}_i.
\end{equation}

\subsection{Adaptive Matrix-Free CG Solver}
\label{subsec:adaptive_cg_solver}

\subsubsection{Matrix-Free CG Iterations}

Although the normal equations in~\eqref{eq:normal_equation} admit a unique solution, explicitly constructing the $N_z\times N_z$ matrix $\mathbf G_i$ is prohibitively expensive. For example, when $N_z=10^5$, storing this matrix alone in single precision requires approximately $40$ GB. Since $\mathbf G_i$ is symmetric positive definite, we solve the system iteratively using CG. CG reduces the local objective along mutually $\mathbf G_i$-conjugate directions and, unlike explicit matrix factorization, requires only matrix--vector products.

Define the composite forward mapping as $a(\mathbf z)=\mathbf H_{\mathrm{ch}} A_k(\mathbf z)$. At the fixed candidate $\hat{\mathbf z}_i$, a JVP of $a$ first maps a latent-space direction $\mathbf p$ to the observation-space variation $\mathbf w=\mathbf L_i\mathbf p$. A VJP then maps $\mathbf w$ back to the latent space, followed by the addition of the damping term:
\begin{equation}
\label{eq:matrix_free_mv}
\mathbf{G}_i \mathbf{p} = \mathbf{L}_i^\top \mathbf{w} + \lambda_i \mathbf{p}, \quad \mathbf{w} = \mathbf{L}_i \mathbf{p}.
\end{equation}
Both products can be evaluated directly via automatic differentiation without explicitly constructing $\mathbf J_i$, $\mathbf L_i$, or $\mathbf G_i$. The initialization vector $\mathbf d_i$ can likewise be obtained using a single VJP. All differentiation operations involve only the local encoder and the known linear channel mapping, without traversing the large video generative network.

At each denoising step, CG starts from a zero correction and maintains the accumulated correction $\boldsymbol\delta_{i,j}$, the normal-equation residual $\mathbf e_{i,j}$, and the search direction $\mathbf p_{i,j}$, where $j$ denotes the number of completed inner iterations. The normal-equation residual is defined as
\begin{equation}
\label{eq:cg_residual}
\mathbf e_{i,j}=\mathbf d_i-\mathbf G_i\boldsymbol\delta_{i,j}
=-\nabla q_i(\boldsymbol\delta_{i,j}).
\end{equation}
The residual $\mathbf e_{i,j}$ measures the violation of the first-order optimality condition and vanishes at the exact local solution. CG starts from $\boldsymbol\delta_{i,0}=\mathbf0$ and $\mathbf p_{i,0}=\mathbf e_{i,0}=\mathbf d_i$. Each iteration uses the matrix-free product in~\eqref{eq:matrix_free_mv} to update the correction and residual. The receiver tests the stopping criterion using these updated quantities before taking another iteration.

\subsubsection{Adaptive Stopping Based on the Remaining Objective Reduction}

A fixed iteration count may incur unnecessary computation for easy subproblems while providing insufficient optimization for difficult ones. Since the ground-truth source video is unavailable at the receiver, we exploit the current solver state to assess the remaining potential for reducing the local objective. Define the achieved objective reduction as $D_{i,j}=q_i(\mathbf0)-q_i(\boldsymbol\delta_{i,j})$ and the optimal objective reduction from a zero correction as $D_i^\star=q_i(\mathbf0)-q_i(\boldsymbol\delta_i^\star)$. Although $D_i^\star$ is unknown, the positive damping coefficient provides a computable upper bound on the remaining objective reduction without requiring an additional solution of the normal equations.

\begin{proposition}[Relative Local Objective-Reduction Guarantee]
\label{prop:cg_relative_accuracy}
For a fixed linearization point and $\lambda_i>0$, under exact arithmetic, any completed iteration $j\ge1$ satisfies
\begin{equation}
\label{eq:local_gain_def}
\begin{aligned}
D_{i,j} &\triangleq q_i(\mathbf{0}) - q_i(\boldsymbol{\delta}_{i,j}) = \frac{1}{2}\boldsymbol{\delta}_{i,j}^\top\left(\mathbf{d}_i + \mathbf{e}_{i,j}\right), \\
D_i^\star &\triangleq q_i(\mathbf{0}) - q_i(\boldsymbol{\delta}_i^\star).
\end{aligned}
\end{equation}
and the remaining objective reduction satisfies
\begin{equation}
\label{eq:remaining_gain_bound}
D_i^\star - D_{i,j} = \frac{1}{2}\mathbf{e}_{i,j}^\top \mathbf{G}_i^{-1} \mathbf{e}_{i,j} \le \frac{\|\mathbf{e}_{i,j}\|_2^2}{2\lambda_i}.
\end{equation}
For finite and positive $D_{i,j}$, if a prescribed threshold $\varepsilon>0$ satisfies
\begin{equation}
\label{eq:stopping_criterion}
R_{i,j} \triangleq \frac{\|\mathbf{e}_{i,j}\|_2^2}{2\lambda_i D_{i,j}} \le \varepsilon,
\end{equation}
then the objective reduction achieved by the current correction satisfies
\begin{equation}
\label{eq:relative_accuracy_guarantee}
\frac{D_{i,j}}{D_i^\star} \ge \frac{1}{1 + \varepsilon}.
\end{equation}
\end{proposition}
The proof is provided in Appendix. The criterion in~\eqref{eq:stopping_criterion} compares an upper bound on the remaining objective reduction with the reduction already achieved. For example, with $\varepsilon=0.1$, a correction satisfying the criterion achieves at least $90.9\%$ of the optimal local objective reduction.

The criterion directly quantifies local objective reduction using only inner products and norms of existing vectors, and $R_{i,j}$ is invariant to any positive rescaling of the normal equations. To bound the worst-case cost, CG terminates once~\eqref{eq:stopping_criterion} is satisfied or a finite iteration cap $m_{\max}\ge 1$ is reached.

\subsection{Overall Algorithm, Channel Analysis, and Complexity}
\label{subsec:alg_and_complexity}
\subsubsection{Overall Algorithm}
Algorithm~\ref{alg:adaptive_cg_rx} summarizes the outer predictor--corrector procedure of ACCoR. The receiver queries the frozen video model only once per denoising step. The inner AdaptiveCG solver refines the fixed candidate and records the actual number $m_i$ of iterations and the stopping status.

\begin{algorithm}[t]

\caption{ACCoR Receiver}

\label{alg:adaptive_cg_rx}
\begin{algorithmic}[1]

\REQUIRE Received observation $\mathbf y$, rate configuration $k$, channel parameters $\mathbf H_{\mathrm{ch}},h,N_0$, frozen modules $A_k,D_{\boldsymbol\phi},\mathbf v_{\boldsymbol\theta},\mathcal D_{\mathrm{vae}}$, empty prompt $\mathbf c_{\varnothing}$, and parameters $\sigma_0,N_{\mathrm{train}},T(\cdot),B,\varepsilon,m_{\max}$.
\ENSURE Reconstructed video $\hat{\mathbf V}$.

\STATE $\gamma_{\mathrm{eff}}\gets10\log_{10}(|h|^2/N_0)$
\STATE $\mathbf y_{\mathrm{eq}}\gets\mathbf H_{\mathrm{ch}}^{-1}\mathbf y$
\STATE $\mathbf z_{\mathrm{rx}}\gets D_{\boldsymbol\phi}(\mathbf y_{\mathrm{eq}},k,\gamma_{\mathrm{eff}})$
\STATE $T\gets T(\gamma_{\mathrm{eff}})$; $\lambda\gets N_0T/(2B)$
\STATE $\boldsymbol\xi_0\sim\mathcal N(\mathbf0,\mathbf I_{N_z})$; initialize $\mathbf x_0$ according to~\eqref{eq:partial_landing_init}
\FOR{$i=0$ \textbf{to} $T-1$}

\STATE Compute $\sigma_i,\sigma_{i+1}$ according to~\eqref{eq:partial_landing_init}
\STATE Predict $\hat{\mathbf z}_i,\hat{\boldsymbol\xi}_i$ without gradient computation using ~\eqref{eq:rf_decomposition}
\STATE Fix $\hat{\mathbf z}_i$; construct the residual and implicit linear operator $\mathbf L_i$ according to~\eqref{eq:symbol_residual}
\STATE $\mathbf d_i\gets\mathbf L_i^\top\mathbf r_i$ (VJP)

\STATE $(\boldsymbol\delta_i,m_i,b_i)\gets\operatorname{AdaptiveCG}(\mathbf d_i,\mathbf L_i,\lambda,\varepsilon,m_{\max})$
\STATE $\mathbf x_{i+1}\gets(1-\sigma_{i+1})(\hat{\mathbf z}_i+\boldsymbol\delta_i)+\sigma_{i+1}\hat{\boldsymbol\xi}_i$
\ENDFOR
\STATE $\hat{\mathbf V}\gets\mathcal D_{\mathrm{vae}}(\mathbf x_T)$
\RETURN $\hat{\mathbf V}$
\end{algorithmic}
\end{algorithm}

In Algorithm~\ref{alg:adaptive_cg_rx}, $b_i$ is the stopping-criterion attainment flag, and $\lambda=\lambda_i$ remains constant on the uniform grid. Here, $\operatorname{AdaptiveCG}(\cdot)$ executes the matrix-free CG iterations in Section~\ref{subsec:adaptive_cg_solver} using~\eqref{eq:matrix_free_mv} and~\eqref{eq:stopping_criterion}, terminating once $R_{i,j}\le\varepsilon$ or the iteration cap $m_{\max}$ is reached.

\subsubsection{Channel Adaptivity and Numerical Properties}

The refinement is formulated in the original receive domain, requiring no change to the solver structure for AWGN and block-flat Rayleigh fading channels. For $h\ne0$, using $\mathbf H_{\mathrm{ch}}^\top\mathbf H_{\mathrm{ch}}=|h|^2\mathbf I$ and $\mathbf y=\mathbf H_{\mathrm{ch}}\mathbf y_{\mathrm{eq}}$ yields $\mathbf L_i^\top\mathbf L_i=|h|^2\mathbf J_i^\top\mathbf J_i$ and $\mathbf d_i=|h|^2\mathbf J_i^\top(\mathbf y_{\mathrm{eq}}-A_k(\hat{\mathbf z}_i))$. Dividing both sides of~\eqref{eq:normal_equation} by $|h|^2$ gives the equivalent normal equations in the equalized domain:
\begin{equation}
\label{eq:rayleigh_eq_normal}
\left(\mathbf{J}_i^\top \mathbf{J}_i + \mu_i \mathbf{I}_{N_z}\right)\boldsymbol{\delta}_i^\star = \mathbf{J}_i^\top \big(\mathbf{y}_{\mathrm{eq}} - A_k(\hat{\mathbf{z}}_i)\big).
\end{equation}
For a uniform grid, the equivalent damping coefficient is
\begin{equation}
\label{eq:rayleigh_eq_mu}
\begin{aligned}
\mu_i&\triangleq\frac{\lambda_i}{|h|^2}=\frac{T}{2B\Gamma_{\mathrm{eff}}},\\
\Gamma_{\mathrm{eff}}&\triangleq10^{\gamma_{\mathrm{eff}}/10}=\frac{|h|^2}{N_0},
\end{aligned}
\end{equation}
where $\Gamma_{\mathrm{eff}}$ denotes the effective SNR in linear scale. Equation~\eqref{eq:rayleigh_eq_mu} shows that, for fixed $T$ and $B$, a high effective SNR reduces the equivalent damping, allowing the refinement to place high emphasis on reliable channel observations. Conversely, a low effective SNR increases the damping and limits excessive deviations from the generated candidate. By the scale invariance established in Section~\ref{subsec:adaptive_cg_solver}, both domains yield the same optimal correction and the same stopping ratio $R_{i,j}$, although ACCoR formulates the refinement subproblem in the original receive domain.

Moreover, it follows from $\mathbf G_i=|h|^2(\mathbf J_i^\top\mathbf J_i+\mu_i\mathbf I_{N_z})$ that the largest eigenvalue is at most $|h|^2(\|\mathbf J_i\|_2^2+\mu_i)$ and the smallest eigenvalue is at least $|h|^2\mu_i$. Thus, the spectral condition number satisfies
\begin{equation}
\label{eq:cond_bound}
\kappa_2(\mathbf{G}_i) \le 1 + \frac{\|\mathbf{J}_i\|_2^2}{\mu_i}.
\end{equation}
For the local system $\mathbf G_i\boldsymbol\delta_i^\star=\mathbf d_i$, a smaller $\kappa_2(\mathbf G_i)$ gives a tighter worst-case CG error bound in the $\mathbf G_i$-norm. For fixed $\mathbf J_i,T,B$, decreasing the effective SNR increases $\mu_i$ and tightens the upper bound in~\eqref{eq:cond_bound}. However, since the actual $T$, candidate, and residual may vary with the channel, fewer iterations at low SNR cannot be guaranteed. Positive definiteness also implies $\|\boldsymbol\delta_i^\star\|_2\le\|\mathbf d_i\|_2/\lambda_i$. If $\mathbf J_i$ and $\mathbf r_i$ are bounded and $\lambda_i$ remains bounded away from zero, $|h|\to0$ implies $\mathbf d_i=\mathbf J_i^\top\mathbf H_{\mathrm{ch}}^\top\mathbf r_i\to\mathbf0$; hence, the optimal local correction tends to zero. This property indicates that the refinement mechanism can suppress excessive responses to unreliable observations in deep fades.

\subsubsection{Computational Complexity}

Table~\ref{tab:complexity_comparison} counts the principal operators at the same $T$ denoising steps. Both methods use one JSCC decode and one VAE decode. ACCoR performs one initialization VJP per step and one JVP and one VJP per CG iteration, with $S_m=\sum_{i=0}^{T-1}m_i\le Tm_{\max}$. Its DiT queries use forward inference only.

\begin{table}[t]

\caption{Principal Operator Evaluations per Video Window (Same $T$)}

\label{tab:complexity_comparison}
\centering
\footnotesize
\setlength{\tabcolsep}{2.5pt}
\renewcommand{\arraystretch}{1.2}
\begin{tabular}{lcccc}
\hline

Method & DiT forward & DiT backward & $A_k$ JVP & $A_k$ VJP \\
\hline
DPS-type & $T$ & $T$ & $0$ & $T$ \\
ACCoR & $T$ & $0$ & $S_m$ & $T+S_m$ \\

\hline
\end{tabular}
\end{table}

% ====================================================================

\section{Experimental Setup and Evaluation Results}
\label{sec:experiments}
% ====================================================================

\subsection{Experimental Setup}
\label{subsec:impl_details}

\subsubsection{Datasets, Channel Settings, and Evaluation Metrics}
The JSCC transceiver is trained on the Inter4K~\cite{9982650} training set comprising $1{,}000$ videos. An independent DAVIS\cite{perazzi2016davis} development set is used to determine the receiver schedule and the adaptive modulation strategy for the conventional digital link. The main curves report all 30 sequences of MCL-JCV~\cite{7532610}. The solver and timing studies also use UVG~\cite{10.1145/3339825.3394937} and HEVC Classes B and C~\cite{bossen2010common}. Each sequence contributes one $17$-frame window at $480\times832$ and frame stride one. We consider AWGN and block-flat Rayleigh fading channels over the SNR range of $0$--$20\,\mathrm{dB}$. For AWGN, one noise realization is used per condition. For Rayleigh fading, results are first averaged over three channel realizations for each sequence and then averaged with equal weights across sequences. Perceptual quality is evaluated using LPIPS~\cite{zhang2018lpips} (with an AlexNet backbone) and deep image structure and texture similarity (DISTS)~\cite{ding2020dists}, while pixel-domain fidelity is assessed using peak signal-to-noise ratio (PSNR).

\subsubsection{Model, Training, and Receiver Configurations}
The frozen video latent-space encoder and decoder and the flow-matching velocity field are taken from the pretrained \texttt{Wan2.1-T2V-1.3B} model~\cite{wan2025report} ($N_{\mathrm{train}} = 1000$). The variable-rate latent-space JSCC transceiver supports the rate configuration set $\mathcal{K} = \{1, 2, 4, 6, 8\}$. With the 3D VAE parameters frozen, the JSCC transceiver is trained end-to-end on Inter4K using random $256 \times 448$ spatial crops for $100$ epochs, with the AdamW optimizer, a learning rate of $2\times 10^{-4}$, and BF16 mixed precision. For each mini-batch, $k \sim \mathrm{Unif}(\mathcal{K})$ and $\gamma \sim \mathrm{Unif}[0, 20]\,\mathrm{dB}$ are independently sampled from uniform distributions to minimize the weighted combination of frame-wise LPIPS and latent-space MSE in~\eqref{eq:jscc_train_loss}. The initial noise scale and regularization budget are set to $(\sigma_0,B)=(0.30,0.02)$, and the inner stopping threshold and iteration cap are set to $(\varepsilon,m_{\max})=(10^{-3},32)$.

\subsubsection{Comparison Schemes}
To evaluate the overall perceptual gains, the contribution of channel-consistency refinement, and the behavior of the adaptive stopping mechanism, we conduct paired comparisons between ACCoR and the following five schemes using identical test sequences and channel conditions:
\begin{itemize}
    \item \textbf{JSCC-only}: The coarse reconstructed latent is directly decoded by the 3D VAE without a generative prior or consistency refinement, yielding $\hat{\mathbf{V}}_{\mathrm{jscc}} = \mathcal{D}_{\mathrm{vae}}(\mathbf{z}_{\mathrm{rx}})$.
    \item \textbf{Flow-Prior}: It uses the same coarse JSCC-decoded latent and sampling noise, and sets $\boldsymbol{\delta}_i=\mathbf{0}$ in~\eqref{eq:predictor_corrector_ode}.
    \item \textbf{ACCoR (Fixed CG-$m$)}: A fixed number of $m$ inner CG iterations is performed at each denoising step.
    \item \textbf{DVST}~\cite{wang2023dvst}: A JSCC scheme based on contextual coding and adaptive rate control.
    \item \textbf{H.265/HEVC + LDPC}: A conventional separate source and channel coding link employing H.265/HEVC, rate-$2/3$ 5G NR low-density parity-check (LDPC) channel coding, and adaptive modulation. Transmission and decoding are implemented in Sionna~\cite{hoydis2022sionna} under the same channel-symbol budget.
\end{itemize}

\subsection{Evaluation Results and Ablation Studies}
\label{subsec:eval_results}

\subsubsection{Perceptual Quality and Bandwidth Efficiency}
\begin{figure*}[!tp]
\centering
\includegraphics[width=\textwidth]{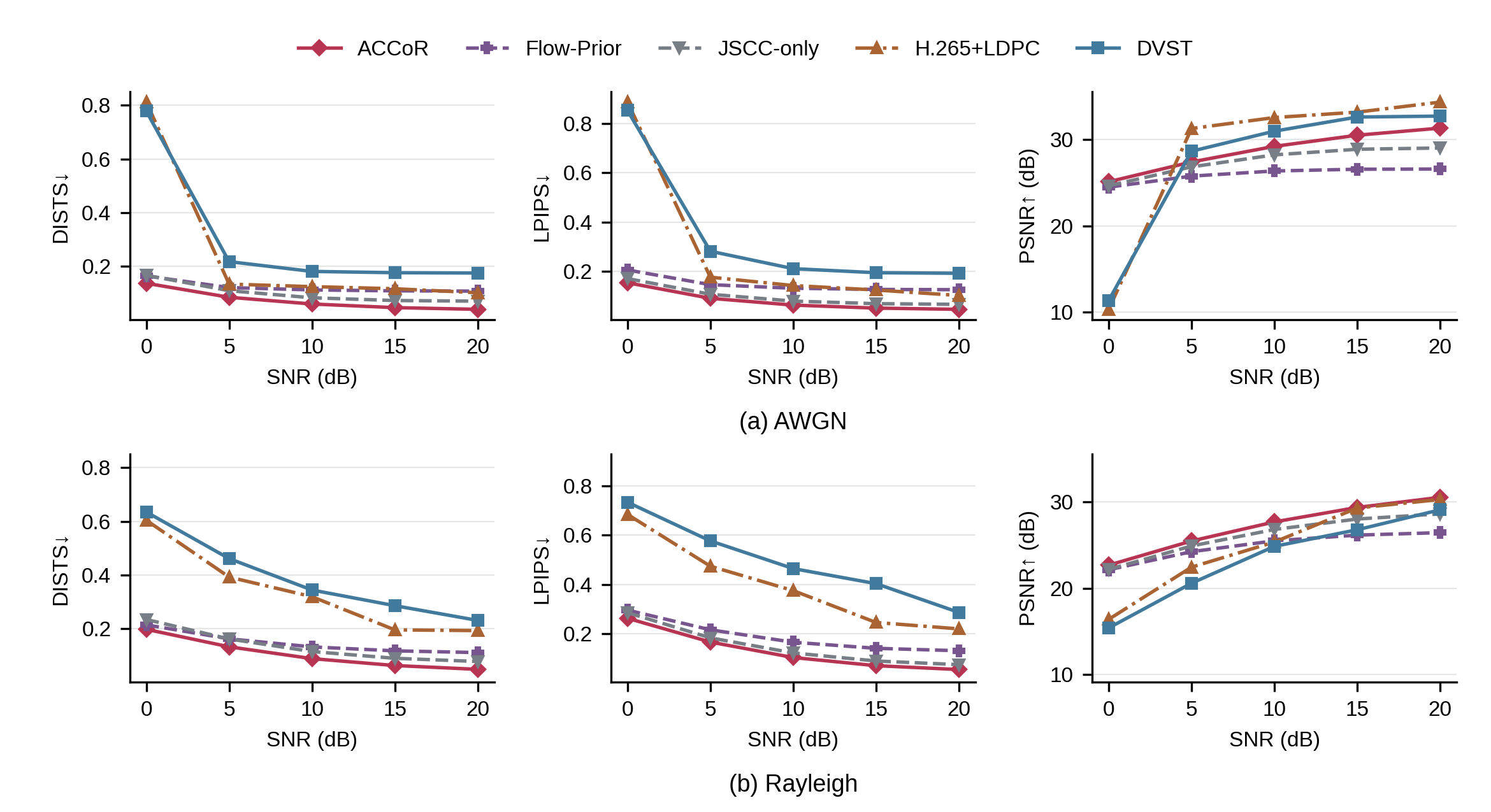}
\caption{Reconstruction performance versus SNR on MCL-JCV. DVST is evaluated at a configuration with a comparable measured CBR.}
\label{fig:mcl_snr}
\medskip\par
\includegraphics[width=\textwidth]{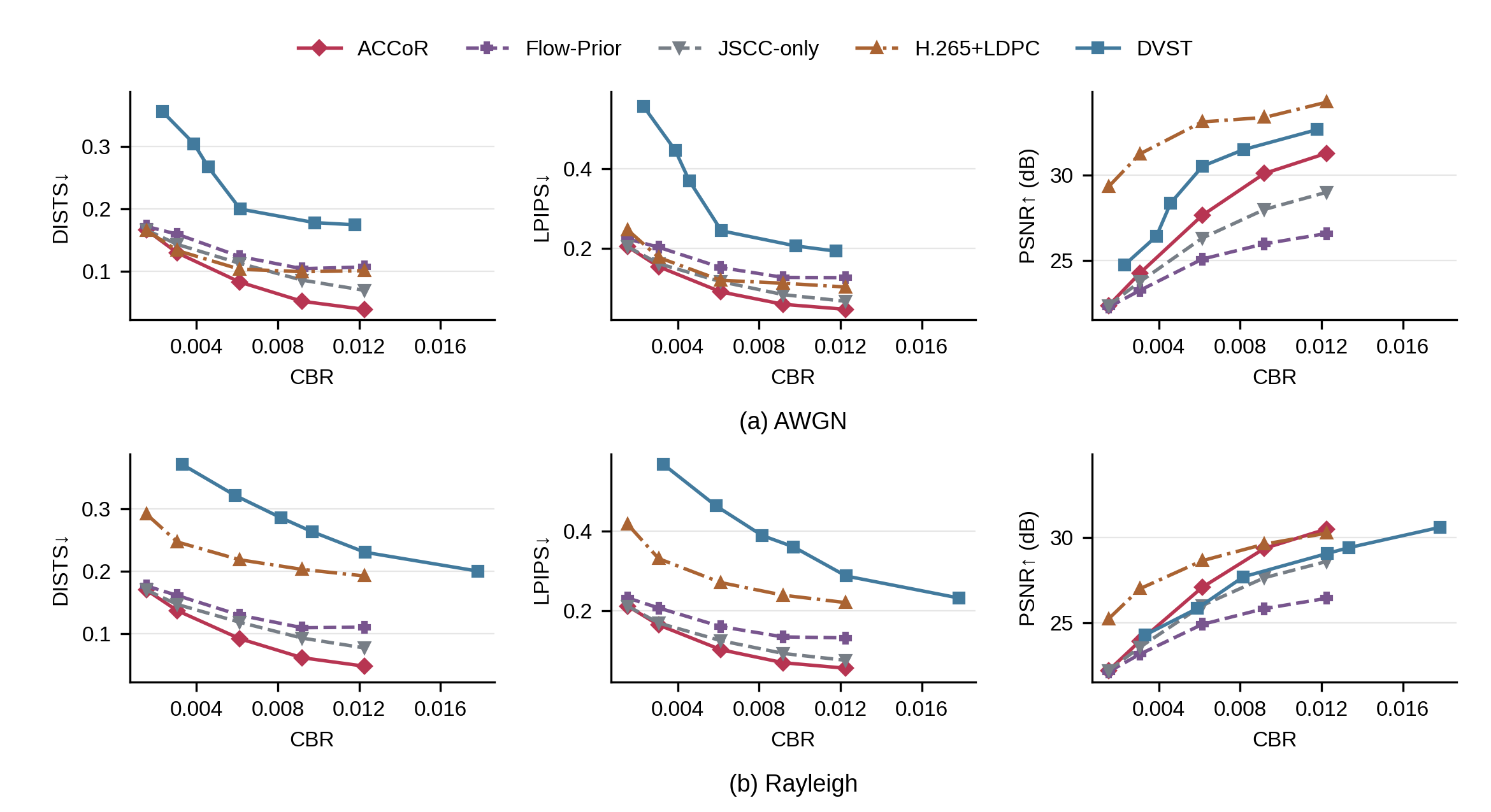}
\caption{Video reconstruction quality versus CBR on MCL-JCV at an SNR of $20\,\mathrm{dB}$.}
\label{fig:mcl_rate}
\end{figure*}

Fig.~\ref{fig:mcl_snr} compares the five schemes at $k=8$ (CBR $0.01225$) across SNRs of $0$, $5$, $10$, $15$, and $20\,\mathrm{dB}$. The perceptual gains of ACCoR over JSCC-only increase with observation reliability. At $20\,\mathrm{dB}$, LPIPS falls by $30.16\%$ in AWGN and $26.44\%$ in Rayleigh, and DISTS falls by $43.88\%$ in AWGN and $38.01\%$ in Rayleigh. ACCoR also improves both perceptual metrics over Flow-Prior. In AWGN at this point, ACCoR yields $54.59\%$ lower LPIPS and $61.39\%$ lower DISTS than H.265/HEVC, whose PSNR is $3.01\,\mathrm{dB}$ higher.

Fig.~\ref{fig:mcl_rate} compares the schemes in terms of their actual CBRs at a fixed SNR of $20\,\mathrm{dB}$. As $k$ increases from $2$ to $8$, the DISTS reduction of ACCoR relative to JSCC-only increases from $9.51\%$ to $43.88\%$ over AWGN and from $6.79\%$ to $38.01\%$ over Rayleigh fading. At very low rates, e.g., $k=1$, ACCoR yields no pronounced improvement because limited channel observations are available to constrain generation.

\subsubsection{Qualitative Reconstruction Results}
\begin{figure*}[!tp]
\centering
\includegraphics[width=0.88\textwidth]{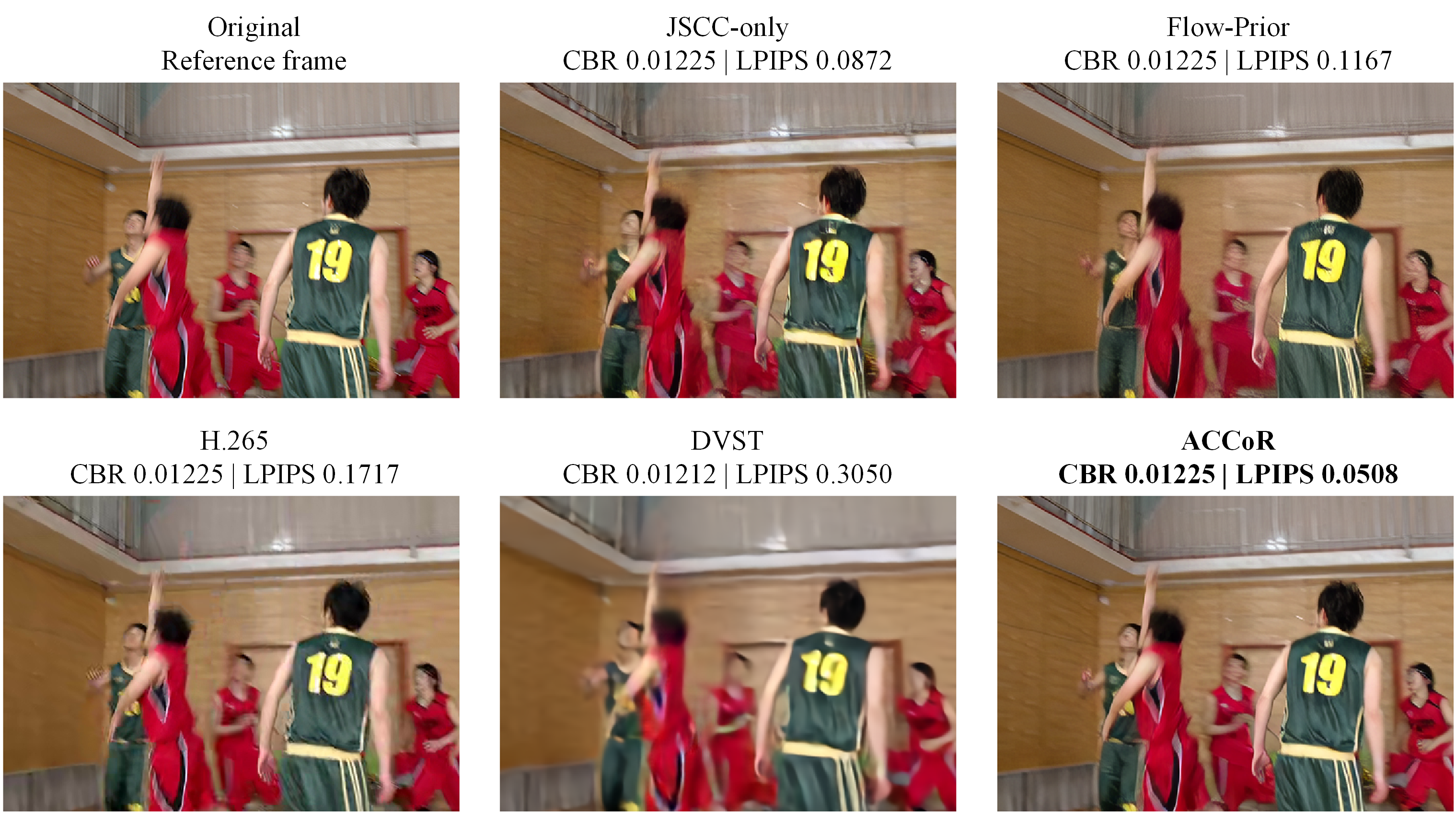}
\caption{Representative qualitative reconstruction results on MCL-JCV.}
\label{fig:videoSRC05_0039_visual}
\end{figure*}

Fig.~\ref{fig:videoSRC05_0039_visual} presents a representative visual comparison on MCL-JCV at an SNR of $20\,\mathrm{dB}$. ACCoR preserves sharper jersey textures and more accurate facial and background details. Flow-Prior and JSCC-only exhibit more pronounced facial distortions, whereas H.265/HEVC and DVST produce smoother local details. At the same CBR of $0.01225$, the full-frame LPIPS values of ACCoR, JSCC-only, and Flow-Prior are $0.0508$, $0.0872$, and $0.1167$, respectively.

\begin{figure}[t]
\centering
\includegraphics[width=\linewidth]{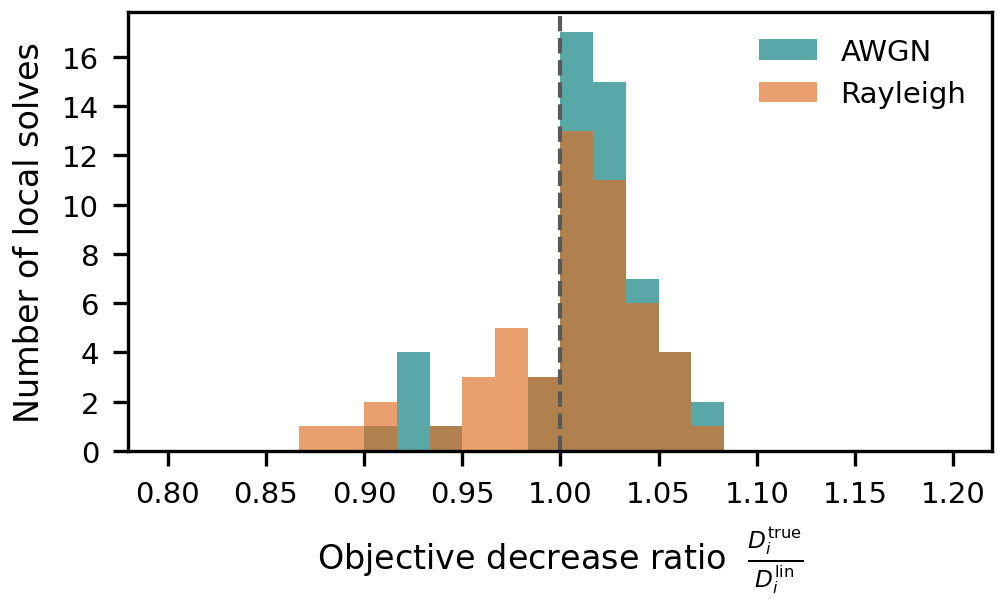}
\caption{Ratio of the actual objective reduction to that predicted by local linearization. The vertical dashed line at unity indicates agreement between the two evaluations for the same correction.}
\label{fig:linearity_gain_ratio}
\end{figure}

\begin{figure}[t]
\centering
\includegraphics[width=\linewidth]{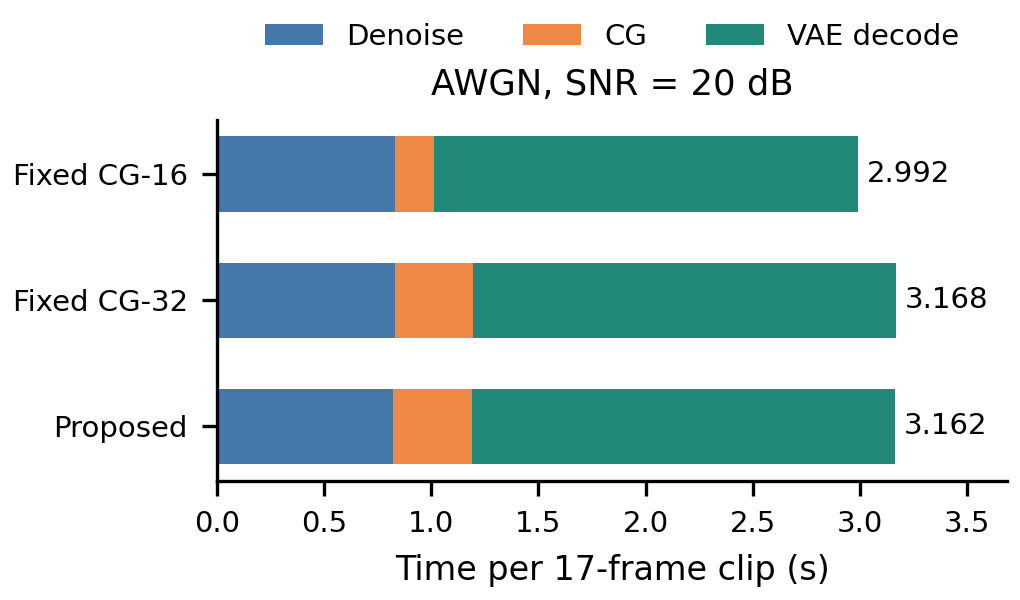}
\caption{Receiver latency per 17-frame video window over AWGN. The stacked bars show the average execution times of the Wan forward pass, CG, and VAE decoding.}
\label{fig:cg_runtime_awgn20}
\end{figure}

\subsubsection{Validity of Local Linearization}
Fig.~\ref{fig:linearity_gain_ratio} compares the objective reduction predicted by the first-order model with the actual reduction under different channel conditions. For each fixed clean candidate $\hat{\mathbf z}_i$, we first obtain the CG correction $\boldsymbol\delta_i$ and then evaluate the two reductions using the same correction and damping coefficient. The predicted reduction $D_i^{\rm lin}=q_i(\mathbf0)-q_i(\boldsymbol\delta_i)$ uses the linearized residual in~\eqref{eq:first_order_taylor}. The actual reduction $D_i^{\rm true}$ replaces that residual with $\mathbf y-\mathbf H_{\mathrm{ch}} A_k(\hat{\mathbf z}_i+\boldsymbol\delta_i)$, while retaining the same regularization term and zero-correction reference. The ratio between the two reductions quantifies the effect of the first-order observation approximation on the predicted objective reduction. The median ratio is $1.016$, and its 5th and 95th percentiles are $0.919$ and $1.061$, respectively. These results indicate close agreement between the predicted and actual objective reductions for the evaluated corrections.

\subsubsection{Local Solver Accuracy and Reconstruction Quality}
Table~\ref{tab:cg_ablation_results} separately evaluates local solver accuracy and final video reconstruction quality. For all fixed candidates, we define the relative objective gap as $E_{i,j}=1-D_{i,j}/D_i^\star$. A high-accuracy reference solution at the same linearization point and its remaining-reduction upper bound are used to conservatively determine whether $E_{i,j}\le10^{-3}$ is satisfied. The proposed rule requires an average of $36.43$ combined JVP and VJP evaluations per denoising step in the inner loop, a reduction of $43.1\%$ relative to CG-32, which attains the same empirical accuracy-attainment rate. Although CG-16 already achieves comparable average reconstruction quality, its attainment rate at the $10^{-3}$ target is only $77.57\%$. The proposed rule adaptively allocates solver iterations across different rates and channel conditions without manual adjustment of the iteration count.

\begin{table}[t]
\caption{Accuracy, Computational Cost, and Reconstruction Quality of Fixed-Iteration and Adaptive CG}
\label{tab:cg_ablation_results}
\centering
\footnotesize
\setlength{\tabcolsep}{2.4pt}
\renewcommand{\arraystretch}{1.12}
\begin{tabular}{lrrrrr}
\hline
& \multicolumn{2}{c}{Local solver} & \multicolumn{3}{c}{Video reconstruction} \\
\cline{2-3}\cline{4-6}
Method & JVP+VJP & Attainment Rate & LPIPS & DISTS & PSNR \\
& per denoising step & (\%) & $\downarrow$ & $\downarrow$ & (dB) $\uparrow$ \\
\hline
CG-1  & 2.00 & 0.93 & 0.1249 & 0.0948 & 26.409 \\
CG-2  & 4.00 & 1.56 & 0.1173 & 0.0883 & 26.795 \\
CG-4  & 8.00 & 5.30 & 0.1126 & 0.0836 & 27.156 \\
CG-8  & 16.00 & 26.48 & 0.1107 & 0.0811 & 27.404 \\
CG-16 & 32.00 & 77.57 & 0.1103 & 0.0802 & 27.559 \\
CG-32 & 64.00 & 99.69 & 0.1104 & 0.0799 & 27.651 \\
Proposed & 36.43 & 99.69 & 0.1104 & 0.0800 & 27.640 \\
\hline
\end{tabular}\\[3pt]
\end{table}

\subsubsection{Selection of the Stopping Threshold}
Table~\ref{tab:cg_threshold} compares different stopping thresholds for matched combinations of video sequences, channel types, noise levels, and rate configurations, with the iteration cap fixed at 32. Compared with $10^{-4}$, using $10^{-3}$ reduces the average number of inner iterations from $21.13$ to $17.72$, corresponding to a reduction of $16.1\%$. Meanwhile, LPIPS and DISTS increase by only $0.018\%$ and $0.063\%$, respectively, and PSNR decreases by only $0.009\,\mathrm{dB}$. Therefore, a stopping threshold of $\varepsilon=10^{-3}$ provides a favorable tradeoff between computational cost and reconstruction quality in the evaluated setting.

\begin{table}[t]
\caption{Effect of the Stopping Threshold on End-to-End Video Reconstruction Quality}
\label{tab:cg_threshold}
\centering
\footnotesize
\setlength{\tabcolsep}{3pt}
\renewcommand{\arraystretch}{1.12}
\begin{tabular}{crrrr}
\hline
$\varepsilon$ & Mean CG iterations & $\Delta$LPIPS & $\Delta$DISTS & $\Delta$PSNR \\
& per denoising step & (\%) & (\%) & (dB) \\
\hline
$10^{-1}$ & 8.35 & $+0.568$ & $+1.364$ & $-0.164$ \\
$10^{-2}$ & 13.35 & $+0.107$ & $+0.341$ & $-0.045$ \\
$\mathbf{10^{-3}}$ & $\mathbf{17.72}$ & $+0.018$ & $+0.063$ & $-0.009$ \\
$10^{-4}$ & 21.13 & $0$ & $0$ & $0$ \\
\hline
\end{tabular}\\[3pt]
\end{table}

\subsubsection{Comparison With Full-Gradient Guidance}
We compare ACCoR with a full-gradient DPS baseline~\cite{chung2023dps,wang2025diffcom} (DPS-Guided) on the same frozen flow model and JSCC transceiver. The comparison in Table~\ref{tab:dps_comparison} uses one $17$-frame clip from each of MCL-JCV, UVG, HEVC Class~B, and HEVC Class~C. We test AWGN and Rayleigh fading at $10$ and $20\,\mathrm{dB}$ with shared received symbols and initialization at $k=8$. The $384\times656$ resolution allows 3D DiT backpropagation to fit within the RTX~4090's $24\,\mathrm{GiB}$ of memory. \textit{DPS-Guided (short)} uses the same $1$--$2$ denoising steps as ACCoR for each test condition, whereas \textit{DPS-Guided (tuned)} selects its schedule and guidance scales on DAVIS.

\begin{table}[t]
\caption{Comparison With Full-Gradient DPS Guidance ($384\times656$, $k=8$)}
\label{tab:dps_comparison}
\centering
\footnotesize
\setlength{\tabcolsep}{2.2pt}
\renewcommand{\arraystretch}{1.10}
\begin{tabular}{lrrrrrr}
\hline
Method & Steps & LPIPS $\downarrow$ & DISTS $\downarrow$ & PSNR $\uparrow$ & Time & Mem. \\
       &       &                    &                    & (dB)           & (s)  & (GiB) \\
\hline
DPS-Guided (short) & 1--2 & 0.1103 & 0.0849 & 26.61 & 3.23 & 21.51 \\
DPS-Guided (tuned) & 8    & 0.0950 & 0.0687 & 27.11 & 8.36 & 21.51 \\
ACCoR              & 1--2 & \textbf{0.0762} & \textbf{0.0560} & \textbf{28.48} & \textbf{1.86} & \textbf{8.28} \\
\hline
\end{tabular}
\end{table}

Extending DPS-Guided to $8$ steps lowers LPIPS by $13.9\%$ but raises end-to-end latency to $8.36\,\mathrm{s}$. ACCoR achieves $19.8\%$ lower LPIPS than DPS-Guided (tuned), cuts latency from $8.36$ to $1.86\,\mathrm{s}$, and reduces peak GPU memory by $61.5\%$ ($21.51$ to $8.28\,\mathrm{GiB}$) by avoiding 3D DiT backpropagation. At the first denoising step, the mean-squared symbol mismatch from the same initial prediction decreases by $80.1\%$ on average with ACCoR and by $19.8\%$ with DPS-Guided (short).

\subsubsection{Receiver Latency}
Fig.~\ref{fig:cg_runtime_awgn20} reports the execution times of the receiver components on an RTX 4090 for AWGN at $20\,\mathrm{dB}$. The JSCC decoding latency is only $1.2\,\mathrm{ms}$ and is therefore omitted. The CG timing includes initialization, CG iterations, and stopping-criterion evaluation. The average receiver latencies of Fixed CG-16, Fixed CG-32, and the proposed method are $2.992,3.168,3.162\,\mathrm{s}$, respectively. At this high-SNR operating point, the proposed method has a latency comparable to Fixed CG-32, whereas Fixed CG-16 exhibits a lower measured latency. VAE decoding is the dominant contributor, accounting for approximately $62.3\%$ of the receiver latency.

% ====================================================================

\section{Conclusion}
\label{sec:conclusion}
% ====================================================================
This paper presented ACCoR, a generative receiver for variable-rate wireless video transmission combining a lightweight latent-space JSCC transceiver with a frozen pretrained video flow model. Starting from the coarse JSCC reconstruction, ACCoR decouples prior prediction from channel-consistency refinement by solving a channel-noise-aware, denoising-step-regularized local quadratic subproblem. Its matrix-free CG solver avoids backpropagation through the video backbone and adaptively terminates using a computable bound on the remaining local objective reduction. Experiments over AWGN and block Rayleigh fading channels confirm substantial perceptual improvements over JSCC-only and unguided generative baselines, while adaptive stopping cuts inner-loop Jacobian-product evaluations by $43.1\%$ relative to fixed 32-iteration CG with comparable reconstruction quality. Future work will explore more effective refinement under extremely tight bandwidth budgets and faster generative and VAE inference to further reduce end-to-end receiver latency.

% ====================================================================
% APPENDIX (Appendices B-D commented out to meet the 13-page TWC initial submission limit)
\appendix[Proof of the Relative Local Objective-Reduction Guarantee]
\label{app:proof}
\begin{IEEEproof}
From ~\eqref{eq:scaled_q_expand}, the local objective can be expressed as $q_i(\boldsymbol\delta)=q_i(\mathbf0)-\mathbf d_i^\top\boldsymbol\delta+\tfrac12\boldsymbol\delta^\top\mathbf G_i\boldsymbol\delta$. Using $\mathbf G_i\boldsymbol\delta_{i,j}=\mathbf d_i-\mathbf e_{i,j}$ yields
\begin{equation}
\label{eq:gain_identity_proof}
\begin{aligned}
D_{i,j}=\mathbf d_i^\top\boldsymbol\delta_{i,j}
-\tfrac12\boldsymbol\delta_{i,j}^\top\mathbf G_i\boldsymbol\delta_{i,j}
=\tfrac12\boldsymbol\delta_{i,j}^\top(\mathbf d_i+\mathbf e_{i,j}).
\end{aligned}
\end{equation}
The normal equations imply $\boldsymbol\delta_i^\star-\boldsymbol\delta_{i,j}=\mathbf G_i^{-1}\mathbf e_{i,j}$. Completing the square in the quadratic objective around its unique minimizer and using $\nabla q_i(\boldsymbol\delta_i^\star)=\mathbf0$ gives
\begin{equation}
\label{eq:quadratic_gap_proof}
\begin{aligned}
D_i^\star-D_{i,j}
&=q_i(\boldsymbol\delta_{i,j})-q_i(\boldsymbol\delta_i^\star)\\
&=\tfrac12(\boldsymbol\delta_{i,j}-\boldsymbol\delta_i^\star)^\top
\mathbf G_i(\boldsymbol\delta_{i,j}-\boldsymbol\delta_i^\star)\\
&=\tfrac12\mathbf e_{i,j}^\top\mathbf G_i^{-1}\mathbf e_{i,j}.
\end{aligned}
\end{equation}
Since $\mathbf G_i\succeq\lambda_i\mathbf I_{N_z}\succ\mathbf0$, we have $\mathbf G_i^{-1}\preceq\lambda_i^{-1}\mathbf I_{N_z}$. Substitution into ~\eqref{eq:quadratic_gap_proof} yields ~\eqref{eq:remaining_gain_bound}. When $D_{i,j}>0$ and $R_{i,j}\le\varepsilon$, we have $D_i^\star-D_{i,j}\le\varepsilon D_{i,j}$, or equivalently, $D_i^\star\le(1+\varepsilon)D_{i,j}$. Since $D_i^\star\ge D_{i,j}>0$, dividing both sides by the appropriate positive quantities yields ~\eqref{eq:relative_accuracy_guarantee}.

\end{IEEEproof}

\bibliographystyle{IEEEtran}
\bibliography{ref}

\end{document}